\documentclass[a4paper,11pt]{article}
\usepackage{pos}

\title{Implementation of final-state lepton polarization for 1p1h and 2p2h processes in GENIE}
\ShortTitle{Final-state lepton polarization in GENIE}

\author*[a]{Igor D. Kakorin}
\author[a]{Vadim A. Naumov}

\affiliation[a]{Joint Institute for Nuclear Research,\\
    Bogoliubov Laboratory of Theoretical Physics, Dubna, Russia}

\emailAdd{kakorin@jinr.ru}
\emailAdd{vnaumov@theor.jinr.ru}

\newcommand{\Pol}{\mathcal{P}}
\newcommand{\POL}{\boldsymbol{\Pol}}
\newcommand{\PL}{\mathcal{P}_L}
\newcommand{\PP}{\mathcal{P}_P}
\newcommand{\PT}{\mathcal{P}_T}

\abstract{
The polarization of charged leptons produced in neutrino-nucleus interactions
is an important characteristic of the final state and is relevant for
current and future experiments with accelerator and atmospheric neutrinos.
We have implemented the calculation of the final-state charged-lepton polarization
vector for individual generated events in charged-current (CC) 1-particle--1-hole
(1p1h, or quasielastic (QE)) and 2p2h nuclear models available in GENIE 3.6.2,
including the Smith--Moniz relativistic Fermi gas (SM-RFG) and its extended version with a
phenomenological running axial-mass ansatz (SM-RFG+$M_A^\text{run}$), Valencia (1p1h and 2p2h),
SuSAv2 (1p1h and 2p2h), and Hartree--Fock (HF)-based models.
Most of the considered models provide physical polarization vectors over
the full or nearly full phase space.
SuSAv2 1p1h exhibits unphysical regions at high neutrino energies, while
significant unphysical polarization is found for the Valencia 1p1h model
with random phase approximation (RPA) corrections.
The implemented polarization information can be used in subsequent
simulations of $\tau$ decays and provides an additional observable
for testing nuclear interaction models.
}

\FullConference{43rd International Conference on High Energy Physics (ICHEP 2026)\\
    30 July to 5 August, 2026\\
    Natal, Brazil}

\begin{document}
    
\maketitle

\section{Introduction}

The polarization of the final-state lepton (especially $\tau$) produced in
neutrino-nucleon (${\nu}N$) and neutrino-nucleus (${\nu}A$) CC interactions
is an important characteristic of the final state and is relevant to
ongoing and planned experiments with accelerator and atmospheric neutrinos.
The $\tau$-lepton polarization cannot be measured directly. It is instead
inferred from the kinematic distributions of the $\tau$ decay products.
The lepton polarization vector $\POL = (\PP,\PT,\PL)$ is strongly model dependent:
even relatively minor deviations in a particular model for ${\nu}A$ interactions,
which may be barely noticeable in the predicted exclusive or inclusive cross sections,
can lead to unphysical values of the components of the polarization vector.
For a free nucleon, or for a nuclear target when final-state interactions (FSI)
are neglected, the transverse polarization $\PT$ vanishes within the Standard Model
(SM) in the absence of scalar and tensor interactions, while the perpendicular and
longitudinal components are sensitive to the dynamics of the interaction and the
nuclear environment.

In this work, we implement the final-state charged-lepton polarization
in the GENIE neutrino event generator using the formalism presented
in Ref.~\cite{Kuzmin} for 1p1h and 2p2h interactions%
\footnote{The specific 2p2h mechanisms implemented in GENIE depend on the
          interaction model. In general, the 2p2h category encompasses
          meson-exchange currents (MEC) and other mechanisms; a given
          implementation may, however, include only a subset of these mechanisms.
         }.
The implementation allows the polarization to be calculated on
an event-by-event basis across a broad range of neutrino-interaction models
within the common framework.

\section{Final-state charged-lepton polarization formalism}

The generalized cross sections (elements of the polarization density matrix) for a 
CC reaction on an unpolarized nucleon or nuclear target
$\nu_\ell/\overline\nu_\ell(k) + (Z,A)(p) \to \ell(k') + X(p')$ are
$d^{\,2}\sigma_{\lambda\lambda'} \propto \sum\mathcal{M}\strut_{\!\lambda}\,\mathcal{M}\strut_{\!\lambda'}^*$,
where $\lambda$ and $\lambda'$ denote the helicities of the final-state lepton,
the sum is over the unmeasured spins of the participating hadrons;
$k=(E_\nu,\mathbf{k}_\nu)$ and $k'=(E_\ell,\mathbf{p}_\ell)$ are the four-momenta of the incoming (anti)neutrino
and final-state lepton (with mass $m_\ell$), respectively.
For $\nu_\ell$, the matrix element for a final-state lepton with helicity $\lambda$ is
$\mathcal{M}\strut_{\!\lambda} \propto j_\lambda^{\alpha}(k,k')J_\alpha(p,p')$,
with the corresponding charge-conjugated expression for $\overline\nu_\ell$.
Here $j_\lambda^{\alpha}$ and $J_\alpha$ are, respectively, the leptonic (fixed by the SM)
and hadronic (dependent on the nuclear-interaction model) currents.
The cross section $d^{\,2}\sigma_{\lambda\lambda'}$ can be expressed in terms of six 
model-dependent Lorentz-invariant structure functions $W_i$, $i=1,\ldots,6$, 
whose specific forms depend on the target and the nuclear-interaction model 
and whose contributions are determined by the kinematics of the specific processes 
(1p1h, 2p2h, etc.).

The components of the polarization vector $\POL$ are defined as
\begin{equation}
    \label{polarizationComponents}
        \PP
        =\frac{d^{\,2}\sigma_{+-}+d^{\,2}\sigma_{-+}}
        {d^{\,2}\sigma},\quad
        \PT
        =i\,\frac{d^{\,2}\sigma_{+-}-d^{\,2}\sigma_{-+}}
        {d^{\,2}\sigma}, \quad
        \PL
        =\frac{d^{\,2}\sigma_{++}-d^{\,2}\sigma_{--}}
        {d^{\,2}\sigma},
\end{equation}
where $d^{\,2}\sigma=d^{\,2}\sigma_{++}+d^{\,2}\sigma_{--}$ is the
double-differential cross section for unpolarized final-state lepton production.
The quantities defined by Eq.~\eqref{polarizationComponents} can also be expressed
in terms of the structure functions $W_i$, which therefore provide
a direct link between the interaction model and the predicted polarization
of the final-state lepton: 

\begin{align*}
    \PP =
    &\ \mp\frac{m_\ell\sin\theta}{2M\mathcal{R}_\pm}
        \left(2W_1-W_2\pm \frac{E_\nu}{M}W_3-\frac{m_\ell^2}{M^2}W_4
        +  \frac{E_\ell}{M}W_5\right),\\
    \PT =
    &\  - \frac{m_{\ell}|\mathbf{p}_\ell|\sin\theta}{2M^2\mathcal{R}_\pm}\,W_6, 
    \qquad \qquad [W_6=0\ \text{in the Standard Model}] \\
    \PL =
    &\ \mp 1 
        \pm\frac{m_\ell^2}{M^2\mathcal{R}_\pm}\!\!
        \left\{\left[\left(\dfrac{2M}{E_\ell+|\mathbf{p}_\ell|}\right)W_1 
        \pm\left(\frac{E_\nu-|\mathbf{p}_\ell|}{E_\ell+|\mathbf{p}_\ell|}\right)W_3\right]
        \cos^2\frac{\theta}{2}\right. \\
    &\ \hspace{10.0mm}
        + \left.\left[\left(\frac{M}{E_\ell+|\mathbf{p}_\ell|}\right)W_2
        + \left(\frac{E_\ell+|\mathbf{p}_\ell|}{M}\right)W_4-W_5\right]\sin^2
          \frac{\theta}{2}\right\}, \\
    \mathcal{R}_\pm =
    &\    \left(\frac{E_\ell-|\mathbf{p}_\ell|\cos\theta}{M}\right)
          \left(W_1+\frac{m_\ell^2}{2M^2}W_4\right)
        + \left(\frac{E_\ell+|\mathbf{p}_\ell|\cos\theta}{2M}\right)W_2  \\ 
    &\ \hspace{10.0mm}
       \pm\left[\left(\frac{E_\nu+E_\ell}{M}\right)
          \left(\frac{E_\ell-|\mathbf{p}_\ell|\cos\theta}{2M}\right)-\frac{m_\ell^2}{2M^2}\right]W_3
        - \frac{m_\ell^2}{2M^2}W_5,
\end{align*}\\[-4.0mm] 
where the upper (lower) sign corresponds to $\nu_\ell$ ($\overline\nu_\ell$) interactions,
$M$ is the target mass and $\theta$ is the lepton scattering angle.
The degree of polarization, $|\POL|=\sqrt{\PP^2+\PT^2+\PL^2}$, satisfies $0\leq|\POL|\leq1$.
In the ultrarelativistic limit ($\mathbf{p}_\ell^2 \gg m_\ell^2$), $\PP$ and $\PT$ vanish, 
while $\PL \to \mp1$ for $\ell^\mp$.

It is worth noting that, in the SM, $W_6=0$ (and hence $\PT=0$) thanks to the
$T$-invariance of the fundamental QCD hadron vertex, and reflecting the absence
of second-class currents. However, FSI, such as hadron rescattering and absorption,
can generate complex absorptive phases (through spin-orbit coupling), thereby modifying
the kinematics and angular-momentum structure of the process and, consequently,
the lepton polarization vector, possibly inducing a small $\PT$.

\section{Interaction models and implementation in GENIE}

  The interactions considered here are 1p1h and 2p2h. 
  In the 1p1h case, the incoming neutrino or antineutrino
  interacts with a single nucleon in the nucleus. In 2p2h interactions, the
  reaction involves a correlated nucleon pair and produces two outgoing nucleons.
  Several nuclear models, including SM-RFG~\cite{SmithMoniz} and 
  SM-RFG+$M_A^\text{run}$~\cite{Kakorin:2021axo}, 
  describe the nucleus as a degenerate Fermi gas with relativistic kinematics, 
  using the modifications of Refs.~\cite{KLN2008}. The SuSAv2~\cite{SuSAv2}
  and Valencia models~\cite{Valencia1, Valencia2} both provide descriptions
  of 1p1h and 2p2h interactions. SuSAv2 combines the superscaling-function
  approach with a microscopic 2p2h contribution, whereas the Valencia model
  uses a local Fermi-gas description together with a microscopic many-body
  calculation.
  The HF+CRPA model~\cite{HF} employs an HF ground state and treats the outgoing
  nucleon as a distorted wave in the HF potential, supplemented by continuum
  random-phase-approximation (CRPA) corrections accounting for long-range nucleon
  correlations.

\begin{figure*}[!htb]                  
  \centering
  \includegraphics[width=0.880\textwidth] 
  {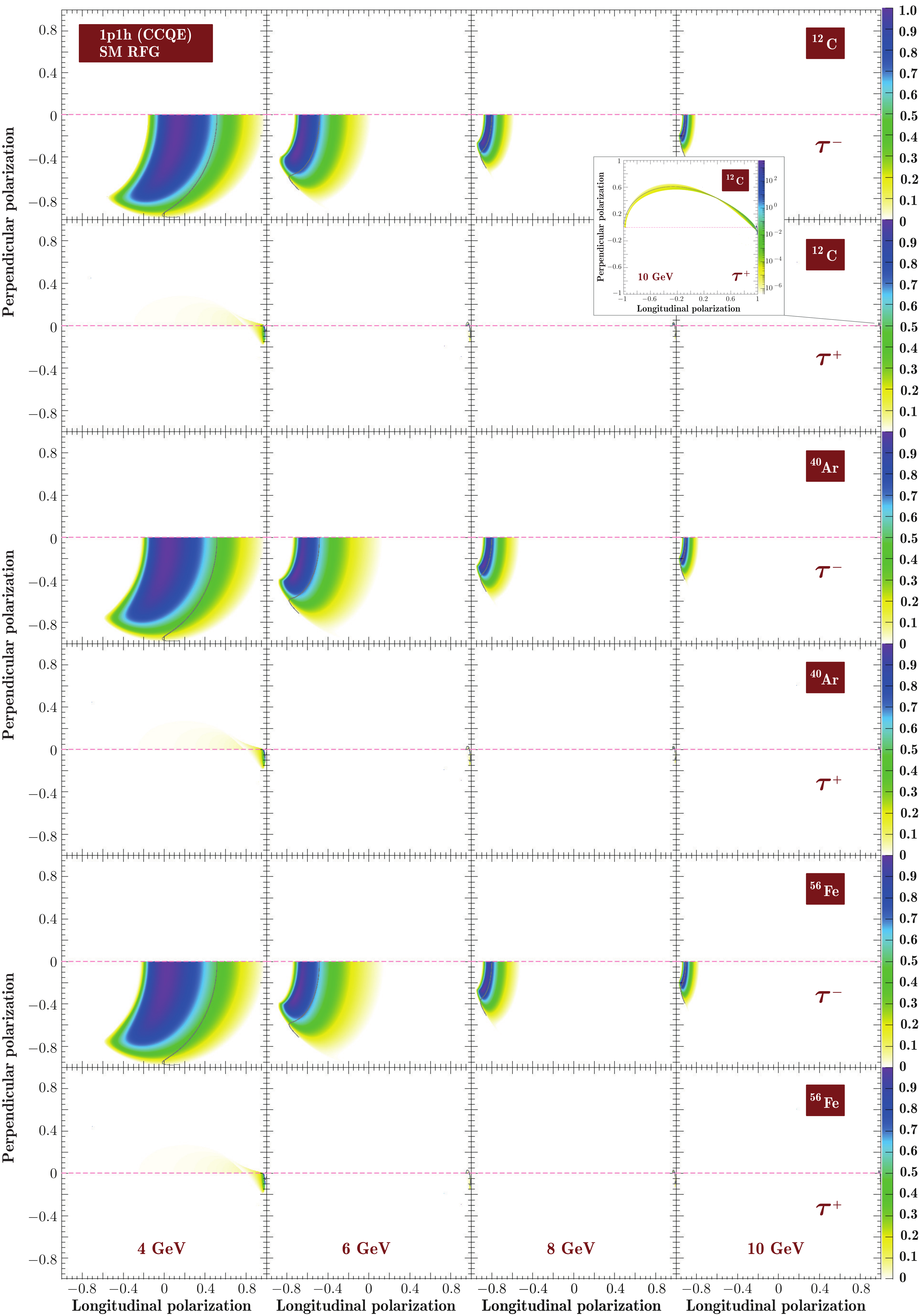}
  \caption{
     The $\mathcal{P}_L-\mathcal{P}_P$ diagram for the final-state $\tau$ lepton,
     produced in 1p1h scattering. Calculations are made using the simple SM-RFG
     model with the standard dipole axial form factor, for three experimentally
     relevant targets and a free nucleon (displayed as a gray contour) at
     four $\nu_\tau/\overline\nu_\tau$ energies (indicated at the bottom).
     The inset reveals regions of very small double-differential cross sections
     for the carbon target, nearly invisible on the linear scale, using a much
     wider logarithmic color scale.   
    }
  \label{Fig:figure_6x4_model0_PP_vs_PL_Linear+Insert}
  \end{figure*}

  For each generated event, the resulting polarization vector is calculated and
  stored together with the event information, allowing the physicality condition 
  $|\mathbf{\POL}|\leq1$ to be tested on an event-by-event basis.
  The polarization is studied for three experimentally relevant target nuclei.
  Figure~\ref{Fig:figure_6x4_model0_PP_vs_PL_Linear+Insert} shows, as a
  representative example, the double-differential cross section as a function
  of the longitudinal and perpendicular polarization components for the simple
  SM-RFG model, for neutrino and antineutrino scattering off carbon, argon,
  and iron nuclei, as well as off a free nucleon (shown as a gray contour),
  at (anti)neutrino energies of 4, 6, 8, and 10~GeV.
  For each energy and target, the differential cross section is normalized to
  its maximum value, so that the color scale ranges from 0 to 1; thus, each
  panel also shows the relative event yield across the polarization plane for
  a monochromatic (anti)neutrino beam.
  The inset shows nearly the entire polarization phase space for carbon on a
  logarithmic color scale, revealing regions with very small cross sections;
  the picture for the other nuclear targets is essentially the same and
  therefore does not require additional insets.
  Near the $\tau^-$ production threshold, the region of the polarization
  phase space where the differential cross section is appreciably nonzero
  is characterized by large $\PP$ and a strong deviation of $\PL$ from $-1$.
  As the neutrino energy increases, this region becomes narrower, with $\PP$ 
  approaching zero and $\PL$ approaching $-1$.
  For $\tau^+$ production, the behavior is different: the region with a
  sizable differential cross section is concentrated near zero $\PP$ and
  $\PL$ close to $+1$. The results for carbon, argon, and iron are almost
  identical, despite their different nuclear compositions.
  In contrast, scattering on nuclei populates a substantially broader region
  of the phase space than scattering on a free nucleon.

\section{Selected results}

\begin{figure}[!hbt]
    \centering
    \includegraphics[width=0.8\textwidth]{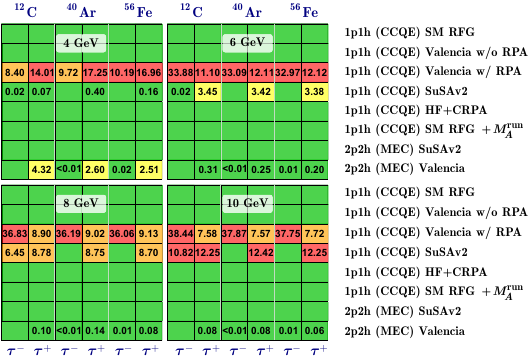}
    \caption{Percentages of generated events with 
            $|\POL|>1$, for the interaction models and nuclei considered.}
    \label{fig:unphysical}
\end{figure}

To quantify the presence of unphysical polarization, we define
$f_{\text{unphys}} = N(|\POL|>1)/N_{\text{total}}$,
where $N_{\text{total}}$ is the total number of events generated with a given model.
The resulting fractions for the nuclear models and nuclei considered
are shown in Fig.~\ref{fig:unphysical}.
The models can be classified according to the physicality of their predicted
polarization. The SM RFG (with and without the $M_A^\text{run}$ ansatz),
the HF+CRPA model, the Valencia 1p1h model without RPA corrections, and the
SuSAv2 2p2h model give physical polarization over the full phase space for
all considered nuclei.
The Valencia 2p2h model is physical over almost the entire phase space.
Only rare anomalies occur at low neutrino energies, predominantly for
$\tau^+$ production. In contrast, SuSAv2 1p1h exhibits unphysical
polarization in regions of high neutrino energy for all considered nuclei,
again predominantly for $\tau^+$.
The most pronounced effect is observed for the Valencia 1p1h model with RPA
corrections, for which unphysical polarization occurs over a significant
fraction of the phase space for all considered nuclei.

The fraction of events with $|\POL|>1$ is negligible for most models,
while it becomes appreciable for SuSAv2 1p1h and is particularly large
for Valencia 1p1h with RPA corrections. Importantly, unphysical polarization
is not necessarily accompanied by an unphysical cross section.
The Valencia 1p1h model with RPA provides an example in which
the differential cross sections remain physical despite a significant
fraction of events having $|\POL|>1$.
For the models other than Valencia 1p1h with RPA and SuSAv2 1p1h, excluding
events with $|\POL|>1$ does not affect the total event rates or the
differential distributions within the studied samples.

\section{Conclusions and outlook}

We have implemented final-state charged-lepton polarization in GENIE for CC
1p1h and 2p2h interactions. The implementation provides the polarization
vector on an event-by-event basis and can therefore be used directly in
subsequent simulation stages. Most of the models examined give physical
polarization over the full or nearly full phase space. Rare low-energy
anomalies are observed for Valencia 2p2h, predominantly in $\tau^+$
production. SuSAv2 1p1h produces unphysical polarization at high neutrino
energies, while the Valencia 1p1h model with RPA corrections exhibits
unphysical polarization over a significant fraction of the phase space.
The polarization output can be used in $\tau$-decay chains, since the angular
and momentum distributions of $\tau$-decay products depend on the polarization
of the parent $\tau$. Its integration with TAUOLA~\cite{TAUOLA} is therefore
a natural next step.
The implementation can also be extended to scenarios with non-standard
neutrino interactions, in which a non-zero transverse polarization component
may occur. The results demonstrate that final-state lepton polarization
provides an additional observable for testing nuclear-interaction models and
may become particularly relevant for next-generation neutrino experiments.


\begin{thebibliography}{12}
   
   \bibitem{Kuzmin}
   K.~S.~Kuzmin, V.~V.~Lyubushkin and V.~A.~Naumov,
   \textit{Mod.\ Phys.\ Lett.\ A} {\bf 19} (2004) 2815--2829.
   
   \bibitem{SmithMoniz}
   R.~A.~Smith and E.~J.~Moniz,
   \textit{Nucl.\ Phys.\ B} {\bf 43} (1972) 605--622;
   Errat.: {\it ibid.} {\bf 101} (1975) 547.
   
   \bibitem{Kakorin:2021axo}
   I.~D.~Kakorin, K.~S.~Kuzmin and V.~A.~Naumov,
   \textit{Eur.\ Phys.\ J.\ C} \textbf{81} (2021) 1142.
   
   \bibitem{KLN2008}
   K.~S.~Kuzmin, V.~V.~Lyubushkin and V.~A.~Naumov,
   \textit{Eur.\ Phys.\ J.\ C} {\bf 54} (2008) 517--538.
           
   \bibitem{SuSAv2}
   S.~Dolan, G.~D.~Megias and S.~Bolognesi,
   \textit{Phys.\ Rev.\ D} {\bf 101} (2020) 033003.
   
   \bibitem{Valencia1}
   J.~Nieves, I.~Ruiz Simo and M.~J.~Vicente Vacas,
   \textit{Phys.\ Rev.\ C} {\bf 83} (2011) 045501.
   
   \bibitem{Valencia2}
   R.~Gran et al.,
   \textit{Phys.\ Rev.\ D} {\bf 88} (2013) 113007.
   
   \bibitem{HF}
   S.~Dolan, A.~Nikolakopoulos, O.~Page et al.,
   \textit{Phys.\ Rev.\ D} {\bf 106} (2022) 073001.
   
   \bibitem{TAUOLA}
   M.~Chrzaszcz, T.~Przedzinski, Z.~Was and J.~Zaremba,
   \textit{Comput.\ Phys.\ Commun.} {\bf 232} (2018) 220--236.
  \end{thebibliography}
\end{document}